# Infrastructural governance of particle physics communication before the Web: SLAC’s preprints newsletter as boundary object and cultural technique

Phillip H. Roth
RWTH Aachen University
phillip.roth@khk.rwth-aachen.de

## Abstract

This article investigates the SLAC library’s weekly preprints newsletter “Preprints in Particles and Fields,” which was launched in 1969. Drawing on media studies into cultural techniques and STS scholarship on infrastructures and boundary objects, it views it as a socio-material technology that helped scale the governance of preprint communication in particle physics into a global metadata-driven information infrastructure. The text argues that, by abstracting information about preprints from its physical medium an arranging it as metadata, the bulletin not only helped stabilize physics communication globally but also configured users to see the physics field through the lens of metadata and library information. The socio-material assemblage of the newsletter created a common identity of preprints and provided an instrument of social and intellectual control. Furthermore, by maintaining a common identity across space but also remaining plastic enough, it functioned as a boundary object to align competing epistemic and institutional interests across three different social worlds – librarians aiming to control preprint exchange, physicists surveilling competition in the field, and journal editors policing the boundaries of formal publishing. The paper concludes by looking at what the SLAC case can teach about current debates on open access and open science.

## Keywords

# Introduction

In a 1971 article in “The SLAC News,” the internal bulletin for employees at the Stanford Linear Accelerator Center, the author, SLAC librarian Louise Addis (1971, p. 2), calls “preprints” the “underground press of the particle-physics world.” As she explains:

> “Like many other products of underground presses, preprints are not for sale, but are obtained by being on mailing lists, by knowing somebody else who is, by having a library that makes a real effort to collect them, or by finding out about a particular item in time to write the author for a copy.” (ibid.)

Preprints have been essential for communication in particle physics since at least the 1940s (Kaiser, 2005). But their exchange remained widely informal and private well into the 1960s. This caused a series of problems for scaling the communication infrastructure, especially as the field grew and expanded globally: bibliographically, preprints constituted a genre of so-called “gray literature,” similar to technical reports; unindexed items distributed through informal channels that were difficult to control or classify. Socially, private preprint exchange networks tended to create what CERN librarian Luisella Goldschmidt-Clermont (2002 [1965]), a contemporary observer, called “a privileged class;” “invisible colleges” (Crane, 1972) with an advantaged access to the newest preprints because of strong social ties to networks spanning several leading international physics hubs like CERN, Fermilab, or SLAC, while those on the periphery were disadvantaged informationally.

The Atomic Energy Commission attempted to find a solution to the problem of preprints in the mid-1960s through the “Physics Information Exchange” (PIE) project (Moravcsik, 1966). The idea was to create a central clearinghouse to distribute preprints directly to participating research institutions, taking inspiration from the Information Exchange Groups project in biology sponsored by the National Institutes of Health (NIH) only a few years earlier (Cobb, 2017). “The principal advantage” of such a system, Crane (1972, p. 121) notes, “is that of making available to all scientists in a given area unpublished information that formerly has been available only to the more active scientists and research associates.” (Crane, 1972, p. 121) However, PIE met with fierce backlash from journals, who called it a “serious threat to the physics community” (Pasternack, 1966, p. 63). Because the distribution of preprints was exempt from the regulation and curation of journals, the editor of the *Physical Review* characterized it as an “unedited, unrefereed, uncontrolled collection of documents many times larger than any physics journal” (ibid.). Like its biology counterpart, PIE eventually faltered due to the prohibitive high costs of duplicating and mailing preprints around the globe as well as by overwhelming recipients with unwanted papers (Crane, 1972, p. 122; Rosenfeld et al., 1970, p. 2).

Recent sociological-historical research has emphasized the role of libraries in formalizing preprint communication and establishing an information infrastructure in the field (Roth, 2026a). Instead of circulating full manuscripts, as the PIE project proposed, the library at CERN, for instance, began soliciting preprints from physicists in the late 1950s and 1960s to create a public accession list and put recent papers on display in the reading room. By locally centralizing and standardizing preprint documentation, the library was the first to help formalize the infrastructure, prefiguring practices of preprint handling that continue to exist on arXiv and other preprint servers today (Roth, 2026b). This article adds to the recent research into the role of libraries in establishing the pre-Web preprint infrastructure, by looking at a crucial information tool engineered at the library of SLAC.

In 1969, the laboratory’s library launched a weekly newsletter called “Preprints in Particles and Fields” (PPF) (Rosenfeld et al., 1970). PPF was created from the “Stanford Physics REtrieval System” (SPIRES), rather than being built manually by librarians like the CERN list. SPIRES was a collaborative bibliographic database project between the Stanford Communication Department and the SLAC library utilizing the university’s IBM 360 mainframe computer (Parker, 1971; cf. Bourne & Hahn, 2003, pp. 81–86). The system managed different bibliographic collections, including preprints, and conventional genres like journals and conference proceedings. PPF was not only comprehensive. But the newsletter was also distributed to a worldwide community of subscribers via airmail. It provided a handy overview of recent preprints through a list of entries using standardized metadata, i.e., library catalog information (Pomerantz, 2015) for “Author,” “Title word,” “Report number,” “Citation,” “Date,” as well as a subject keyword index that was contributed by a bibliographic project of the library at the German Electron Synchrotron (DESY) in Hamburg (Addis, 1970, p. 15). Additionally, PPF featured a section called “Anti-Preprints,” which tracked papers that in the meantime had become part of the scientific record as journal articles, making their preprint counterpart superfluous (Rosenfeld, et al. 1970; Goldschmidt-Clermont, 2002 [1965]). The newsletter and database served as central sources of information on physics preprints before the emergence of the Web.

In the following, I will investigate how the SLAC library helped scale the governance of preprint communication in particle physics into a global metadata-driven information infrastructure through its newsletter. While bibliographic indexes are often treated as neutral and passive mirrors of scientific output, I argue that SLAC’s PPF acted as a socio-material technology, an information instrument with the capacity for social organization (cf. Roth, 2025). Not only did it help stabilize physics communication globally and across different social worlds; by abstracting information about preprints from its physical medium, it also configured users to see the field through the lens of metadata and library information.

To understand how a mundane weekly bulletin with standardized bibliographic information helped structure preprint communication on a global scale, I draw on media-materialist approaches to cultural techniques, paper technology, and listing practices (Young, 2017; Gitelman, 2014; Krajewski, 2011; Peters, 2015; Siegert, 2015; Vismann, 2008), bringing them into conversation with STS scholarship on infrastructural inversion and boundary objects (Bowker & Star, 1999; Star & Griesemer, 1989; Star, 2010). On the surface, PPF was a simple register of recent preprints in circulation. However, as a kind of “bureaucratic medium” (cf. Young, 2017; Krajewski, 2011; Vismann, 2008), the newsletter also helped create a common identity of preprints and offered ways to monitor the research community’s activities from a distance, providing an instrument of social and intellectual control.

Additionally, I will examine how PPF functioned as a boundary object (Star & Griesemer, 1989), whose rigid and standardized bibliographic rows maintained a common identity across space while remaining plastic enough to serve the competing epistemic and institutional interests of three distinct social worlds – librarians aiming to control and discipline preprint exchange, physicists scanning for priority and surveilling competition in the field, and journal editors policing the boundaries of formal publishing. While this article examines the socio-material architecture of the pre-Web preprint information infrastructure, the crucial invisible and gendered labor of the librarians who created and maintained it (such as Addis at SLAC and Goldschmidt-Clermont at CERN) warrants a dedicated historical treatment elsewhere (cf. Roth, 2026b).

This paper builds on my ongoing research into the history of the preprint infrastructure in physics. It employs historical sources as well secondary literature on the history and sociology of physics, STS and infrastructure studies, as well as media studies to make a conceptual argument about how SLAC’s preprints bulletin manifested a global infrastructure that reorganized informational practices and aligned institutional interests across various social realms. Next to contributing to STS research on the socio-material configuration of information infrastructures, the text furthermore adds to scholarship into the history of science that highlights the mutual configuration of research cultures and their communication technologies (e.g., Kaiser, 2005; Kelty, 2012; Kohler, 1994) as well as to media histories dealing with informational genres and formats (e.g., Gitelman, 2014; Guillory, 2004)

In the next section, I will outline the conceptual framework, sketching how media-materialist approaches to cataloging, listing, and compiling can illuminate library practices as fundamental cultural techniques and how STS approaches to infrastructures help understand how these practices governed preprint communication “from the background” across different social realms. The text then turns to examining the informational logistics that defined SLAC’s PPF bulletin, before detailing how the newsletter functioned specifically in the worlds of librarians, physicists, and journal editors. I conclude with some general remarks about what we can learn from the SLAC library case for the governance of preprints today.

## Conceptual framework: media materialism and boundary infrastructure

This article combines media-materialist theories of paperwork, lists, and databases with STS scholarship into infrastructures to illuminate how the micro-scale specifics of a weekly bibliographic newsletter simultaneously helped it function as an epistemic stabilizer and a diplomatic instrument on the macro scale. The aim is to perform an “infrastructural inversion” (Bowker & Star, 1999, p. 34) that foregrounds the background bureaucratic machinery of preprint information management to reveal the “interdependence of technical networks and standards” and “the real work of politics and knowledge production” of the pre-Web infrastructure.

By focusing on the material practices of librarians, media-materialist approaches can help explain how preprints were constructed as a stable entity through informational and bureaucratic means and how they influenced the culture of physics communication. Taking inspiration from works on “cultural techniques” (*Kulturtechniken*) (Siegert, 2015) and “logistical media” (Peters, 2015), we can interpret such material practices as contributing to the order of the world in elementary ways; facilitating knowledge and discourse, as well as organizing social life. Rather than reducing media to carriers of messages or channels of communication, Peters (2015, p. 15) calls them “our infrastructures of being, the habitats and materials through which we act and are.” His work directs our attention to how the mundane material environment shapes society and culture: “Logistical media pretend to be neutral and abstract, but they often encode a subtle and deep political or religious partisanship.” (ibid., p. 38; cf. Bowker & Star, 1999) The theory of cultural techniques similarly allows moving “ontology into the domain of ontic operations.” (Siegert, 2015, p. 9) Mundane everyday practices, such as counting, listing, or differentiating are attributed a significance in structuring knowledge systems and processing basic distinctions of society.

I want to apply this understanding to the world of preprint librarians and interpret their material practices, such as sorting, cataloging, and listing, as elementary operations that helped constitute the world of physics communication. As indicated in the introduction, a central problem that preprints posed in the 1960s was their liminal status as so-called “gray literature” (cf. Gitelman, 2014). They circulated outside of formal publishing channels, mostly through private mailing networks, could comprise many forms of unpublished written communication, including drafts, lecture notes, and reports, and became obsolete rather quickly (Kaiser, 2005; Libey & Zaltman, 1967). Subjecting informally circulating papers to a standardized scheme of registration, as librarians did, meant conducting ontological operations that constructed a basic meaning of preprints. Through formal rules and classifications, librarians’ material practices drew distinctions, which singled out a specific notion of “preprint” from the mess of circulating informal scientific formats and, as noted in a 1970 SLAC report on PPF, naturalized it as an “advance copy of an article intended for journal publication” (Rosenfeld et al., 1970, p. 1). A similar administrative and bureaucratic mechanism was at play in the nineteenth century, when the journal article was naturalized as the primary vehicle of scientific knowledge. Through the mammoth project of the *The Catalogue of Scientific Papers*, this format was singled out from other forms of scientific communication, implying specific ideas of scientific authorship and activity, while excluding others (Csiszar, 2017).

The quotidian bureaucratic practices and media employed by physics libraries to produce bibliographic lists additionally acted as cultural techniques on another level. Scholars have argued for the socio-cognitive agency of lists (Young, 2017; Goody, 1977; Vismann, 2008), which we can translate to the SLAC newsletter as a list of preprint titles disassembled into metadata. According to these scholars, lists have a processual function afforded by the discrete nature of the listed items, which can be operationalized into files in a database (Vismann, 2008). Lists enable rapid visual scanning and comparison, next to keeping stock of items. This is because they operate in the language of “tokens” and create a distance to perceiving the world through the narrative form of writing and speaking. Peters (2015, p. 289) therefore likens them to “data processing devices with no concern (or ability) at first to record syntax or designate linguistic sounds relevant to the ear.” Since lists do not strictly belong to the realm of speech and writing, they make possible “a different kind of inspection, the re-ordering and refining not only of sentences, but of individual words.” (Goody, 1977, p. 81)

In the case of libraries, preprints lists were created based on card catalogs acting as “paper machines” (Krajewski, 2011). For the purpose of registering and sorting items, physics librarians dissembled continuous text, decoupling information about preprints from the actual physical medium and its content, turning it into discrete metadata units, which enabled different recombinations and bibliographic orders. Abstracting physics information from the narrative of the written paper helped PPF function as an informational tool on two levels: first of all, it differentiated the qualitative concerns about the content of papers from their form as metadata items; this provided the basis for reconciling preprints communication and the world of physics journals, which dealt with qualitative issues of narrative and argument. Secondly, the discrete metadata, compiled in list form and distributed by air mail, functioned as a new “epistemological tool for observing the world” (Stäheli, 2016, p. 26). In other words, the newsletter helped attune physicists to seeing their discipline as a weekly stream of structured metadata.

Drawing on studies into the political economy of standards and boundary objects (Bowker & Star, 1999; Star & Griesemer, 1989; Star, 2010) can help understand how these material techniques helped govern the global particle physics community. While media materialist research shows how listing, cataloging, and indexing have profound socio-cognitive and cultural effects, STS research on infrastructures has demonstrated how classification schemes and technical standards are materializations of institutional negotiations over authority, labor, and inclusion. In other words, while media materialism foregrounds material operations through which information becomes legible and actionable, infrastructure research allows mapping how socio-technical artifacts coordinate competing institutional worlds.

Through their bureaucratic handling of preprints, librarians introduced standards that came to shape and define the information infrastructure. Standards are “any set of agreed-upon rules for the production of (textual or material) objects.” (Bowker & Star, 1999, p. 13) In the case of physics, for instance, using the preprint infrastructure as an author meant strict compliance to a fixed scheme of interrelated format standards (cf. ibid, p. 37), which included rules about language, abstracts, and subject classification, as well as where to send one’s preprint. These rules developed as a compromise between physicists’ informational needs and the institutional routines of library work, which comprised specific methods to handle and compile bibliographic information. Releasing a weekly preprints accession list, in turn, was a concession to the physics community, for which library staff explicitly prioritized selective filtering over comprehensive indexing. Additionally, PPF’s “Anti-Preprints” list marked the jurisdictional boundary between preprint communication and formal physics publishing by emphasizing the ephemerality of preprints and their transition to the scientific record in article form (Addis, 1971, p. 2).

In this sense, PPF worked as a classic boundary object (Star & Griesemer, 1989). By being sufficiently standardized in the arrangement of its information it maintained its identity across continents, while simultaneously being plastic enough to serve the divergent agendas of intersecting social worlds. Moreover, PPF was an active knowledge infrastructure (Edwards, 2010), a socio-material assemblage of ephemeral documents, authors and readers, mainframe databases, bibliographic rules, and airmail distribution, which constructed how physicists could understand their global research community – while librarians could control a formerly uncontrolled circulation of scientific writing and journal editors could protect their formal gatekeeping authority.

## Information workflows: the logistics of abstracting and compiling preprints metadata

An important reason why libraries in the 1960s began the unorthodox practice of controlling the so-called “gray literature” of preprints was because physicists had a strong desire for “a current awareness communication tool,” which neither the formal publishing landscape nor private mailing networks were able to meet (Goldschmidt-Clermont, 2002 [1965]). In contrast to the leaders of the PIE project, libraries not only knew how to manage limited material resources efficiently but also understood that physicists did not want unsolicited full access to just any preprint in circulation (Libey & Zaltman, 1967); instead, researchers used preprints information as a proxy for tracking trends and developments in the field that were out of their direct reach. As Traweek (1988, p. 120) observes in her ethnography of the particle physics community, physicists “do, write, and talk physics, but rarely read physics;” they rather “scan preprints [i.e., lists of preprints!] in order to know who is writing about what.” (ibid., p. 121) Physicists appeared to have only limited interest in full-text items, as the initiators of PPF report:

> “Experience in the SLAC library (serving 100 to 130 high energy physicists) had indicated that from each list of 50 to 75 preprints, the average user read only two or three preprints. Not more than five or six preprints from one list were of interest to more than two or three people. Of all preprints announced, only 20 to 30 percent were ever requested by anyone.” (Rosenfeld et al., 1970, p. 6)

The library at CERN was the first to recognize this circumstance and made it a guiding principle for its regime of preprints registration and announcement. As a turning point in the community’s preprint communication, it established that preprints were sent to the library instead of to physicists’ private mailing networks. The library created clear formal rules for participation in the infrastructure as well as local standards for the uniform cataloging of preprints from around the globe. The CERN system also conformed to physicists’ demands for information about recent developments by making “hotness,” i.e., relevance of papers to the research interests at the Geneva laboratory, a criterion for selection (Roth, 2026b). In a weekly routine, librarians would manually extract core bibliographic attributes from the submissions and create a public accession list called “CERN preprints & reports.” This list organized recent titles hierarchically according to subject classifications that encoded “hot” topics, thereby also enforcing strict disciplinary boundaries (ibid.). Interested readers could inspect the list in the library reading room as well as at several other (mostly European) research organizations, which received CERN’s list in the mail, and local laboratory staff could also loan recent preprints from the library. The routine began anew with each new batch of preprints arriving at the library.

In 1962, Goldschmidt-Clermont brought the CERN method of preprints management to Stanford, where Addis established a similar regime for the local handling of preprints at the SLAC library; tracking and sorting papers manually to make knowledge of them available to the local research community. In 1967, the library became involved in the SPRIES database project, which used Stanford’s particle physicists as a first test user group and ran on the university’s mainframe computer. The SPIRES project explored the interaction between the retrieval system and its local user community, which was deemed “computer literate and intensely concerned with information.” (Bourne & Hahn, 2003, p. 84) As the project leader explained, SPIRES’s goal was to establish an “augmented catalog:”

> “For Stanford physicists this means providing the capability to search several document collections, including the Stanford Linear Accelerator Center preprint collection, Nuclear Science Abstracts, the DESY index of high-energy physics documents, and a collection of physical journal articles.” (Parker, 1971, p. 213)

To meet this goal, the project pioneered an “online” literature database system, rather than a “batch system,” “that could support multiple files and users.” (Bourne & Hahn, 2003, p. 83) Since the data for the system came from the SLAC library, SPIRES was built on the principle of metadata extraction developed at CERN, although this information was no longer typed up manually but keypunched into IBM punch cards by the local library staff and fed into the mainframe. Next to adding data this way, some libraries, particularly DESY’s in Hamburg, also sent in whole bibliographic collections on magnetic tape to integrate into and update the SPIRES database. The DESY library had been working on a comprehensive High-Energy Physics Index since the early 1960s, a biweekly computer-generated print publication containing a bibliography of recent preprints, conference proceedings, and conventional literature, including an extensive subject keyword, author, and report series index. The inclusion of the DESY Index into the SPIRES database was highly valued by physicists for “the excellence of its keyword indexing and the completeness of its coverage” that allowed users to perform comprehensive document searches (Addis, 1970, p. 15). Whereas the CERN preprints accession list was selective towards the interests of the local research community (Roth, 2026b), SPIRES strived for both timeliness and completeness.

The PPF newsletter was a physical byproduct of the SPIRES database project, not originally intended in its planning. Unlike CERN’s manually curated list, it was a hybrid digital-analog artifact suspended between mid-twentieth century mainframe computing and transoceanic postal networks. It furthermore transcended the list at CERN by, as its initiators note, listing new preprints “once on their first appearance as ephemeral documents and again (in an “Anti-Preprints” section) when they are formally published in a journal.” (Rosenfeld et al., 1970, p. 2) Since its data source was an automated mainframe computer file, rather than a physical card catalog, “the master copy for a weekly list could be computer-produced and duplicated very quickly (preprints received by 5 p.m. Wednesday are included on the list mailed on Friday).” (ibid., p. 6) By early 1970, PPF was “received by about 1600 recipients [in the US and other countries], including 150 high-energy physics preprint libraries, at a cost of about $8 per year per subscriber.” (ibid., p. 7)

SLAC librarians inscribed socio-technical rules directly onto the cover of the weekly bulletin, which is reproduced in figure 1. Before subscribers reached the bibliographic listings, the paratext actively policed the behavioral boundaries between physicists, librarians, and authors. An introductory notice defined PPF’s dual temporal scope: logging new high-energy physics preprints received at the SLAC library during the last week and the “Anti-Preprints” section, which recorded the transition of a preprint manuscript into the record of journals. In bold type, the cover text furthermore prohibited requesting preprints from SLAC, redirecting interested readers instead to the original issuers of a paper: “PLEASE *DO NOT* REQUEST PREPRINTS FROM SLAC, except, of course, those by SLAC authors.” (Rosenfeld et al., 1970, Appendix A) This rule enforced the boundary between the distribution of preprints *information* (organized centrally by SLAC) and *full-text* fulfillment (redirected back to individual authors and local libraries). Furthermore, the front notice described how the SLAC library dealt with unnumbered manuscripts: “’Print’ and ‘Rx’ report numbers are assigned by SLAC to unnumbered preprints and should *not* be used in requests or references.” (ibid.) These codes were strictly internal administrative placeholders. The paratext thereby revealed a subtle stratification within the informal literature that disciplined issuing organizations into adopting standardized institutional identifiers for works issued within their walls. While established report numbers functioned as citable identifiers, SLAC’s temporary “Print” and “Rx” tags remained local library tools.

Through the different cultural techniques that undergirded it, the PPF newsletter decoupled epistemic awareness of a text from the physical transportation of the text itself, through a function media theorists call “compression” (cf. Goody, 1977). It thereby transformed the unmanageable flow of papers into a compact information tool that could be airmailed on a weekly basis. According to Sterne (2015, p. 35), “compression renders a mode of representation adequate to its infrastructure. But compression also renders the infrastructure adequate to representation.” Rather than describing a process that tries to squeeze as much noise out of communication channel, compression understood in this way means the mutual organization of infrastructure and representation in relation to each other. In the case of physics, in other words, rendering the mode of representation in metadata form was not simply the result of stripping bibliographic information from the physical media and narrative of incoming papers to allow worldwide distribution; the infrastructure became premised on representing the literature through standardized metadata because that is how actors in the field perceived the world of physics communication. Physicists and librarians alike could scan the weekly bulletin mailed to them to “decompress” selected entries and metadata into physical form by either requesting copies directly from authors or knowing how to arrange local library preprint displays, which crucially also helped reduce production and labor costs. “The emphasis on speed and completeness allows the use of PPF in place of locally produced accession lists.” (Rosenfeld et al., 1970, p. 7) This might add to the explanations why the PIE project failed with its paper logistics whereas PPF succeeded with its information logistics.

**PREPRINTS**
**in Particles and Fields**

P. O. BOX 4349
STANFORD, CALIFORNIA 94305

Los Altos
Calif.

First-Class Mail
U. S. Postage
PAID 6¢
Permit No. 210

---

26 DECEMBER 1969

PPF-69-48

---

PREPRINTS IN PARTICLES AND FIELDS (PPF) lists new high-energy physics preprints received during the past week at the Stanford Linear Accelerator Center Library. It also provides, in the "Anti-Preprint" section, references to published versions of former preprints.

To obtain a copy of an item on this list, check your own preprint library or write directly to the author. PLEASE *DO NOT* REQUEST PREPRINTS FROM SLAC, except, of course, those by SLAC authors. "Print" and "Rx" report numbers are assigned by SLAC to unnumbered preprints and should *not* be used in requests or references.

PPF is published *weekly* by the SLAC Library in cooperation with the Division of Particles and Fields of the American Physical Society. It is sponsored by the U.S. Atomic Energy Commission Division of Technical Information. The text is produced on a time-sharing computer system through the courtesy of SPIRES (*S*tanford *P*hysics *I*nformation *RE*trieval *S*ystem) and the National Science Foundation.

High-energy physicists and preprint libraries in the Western Hemisphere may request PPF from:

Stanford Linear Accelerator Center Library
Attn: PPF
P.O. Box 4349
Stanford, California 94305

If your address is going to change soon, please fill in your new address below and return this *whole* sheet to us!

PLEASE CHANGE MY ADDRESS TO: ____________________

____________________

____________________

-1-

*FIGURE 1: Cover page of SLAC’s “Preprints in Particles and Fields,” Issue PPF-69-48 (26 December 1969). The page is reproduced from Appendix A of Rosenfeld et al. (1970). Next to postal information for receiving the newsletter, the cover instructs users to request preprints directly from authors and restricts SLAC-assigned “Print” and “Rx” report numbers to internal tracking.*

The routine of PPF’s physical production and distribution furthermore helped synchronize the temporality of high-energy physics. Twareek (1988) has already analyzed how different timescales organize the working lives of particle physicists (e.g., through “beamtime” on detectors). The regular global distribution of bibliographic information adds a further time dimension to the lifetime of physicists. On the local level, CERN had already provided a form of synchronization of physics routines and informational practices through the regular announcement and display of new papers. To learn about interesting developments, physicists became accustomed to visiting the library every week at the same time after the batch of new preprints had arrived. PPF, in turn, helped clock laboratories and libraries around the world to a regular rhythm of weekly preprints news, creating a time-space compressed network that created a shared disciplinary “present” across much of the research field. Today, this function has been taken over by the arXiv preprint repository, where “submissions gathered every day before 4:00 p.m. EST are made publicly available on that evening and then appear in the RSS or mailing list the next morning.” (Delfanti, 2016, p. 638) This indicates the worldwide reach and utilization of SLAC’s standardized bibliographic bulletin and how it helped prefigure social and epistemic structures that still define the field today. The last issue of PPF was mailed in 1993, when physics information transitioned to the Web and SPIRES later turned into the INSPIRE Web-database.

## The world of libraries: standardizing bibliographic control of preprints

Before PPF could function as a global information tool for physicists, it first had to operate as a rigorous cataloguing and classification instrument for librarians. Preprints from around the world arrived at libraries as typed or mimeographed manuscripts, which often lacked consistent formatting, classification, or standardized numbering. Without stable identifiers, however, tracking whether a newly arrived manuscript duplicated an earlier draft or retrieving specific papers from the files was an arduous endeavor. With the steadily growing influx of preprints, libraries were pressed to reinvent their handling and sorting of the newest accessions (Roth, 2026a). In this context, the hybrid socio-material assemblage that PPF represented led to a row of innovations.

First of all, PPF helped elevate standardized report numbers (e.g., SLCA-PUB-… , CERN-TH-… , DESY-1-… ) to a universal organizing anchor for handling preprints, which was a reported desire of preprint librarians (Libey & Zaltman, 1967). Rather than organizing the weekly bulletin primarily by broad subject categories, PPF foregrounded the institutional report code alongside the author and title as a central indexing key. Standardized running report numbers that identified issuing institutions ensured recognizability of the different laboratories and institutes from which a work originated. Importantly, they acted as a key citable identifier to track individual items, and it became customary to cite preprints by their unique organizational alphanumeric code. Today, most major physics laboratories retain institution-specific report numbers and report numbers continue to be a search field on arXiv and other online physics information resources.

From a theoretical perspective, the standardized report number was not only a bureaucratic convenience, though; it was an ontological technology that stabilized an ephemeral draft into a discrete and citable information object (until it was eventually succeeded by a journal issue identity). Whereas the practice of bibliographically handling preprints had given the format an overall conceptual identity, binding a fluid working paper to an institutional prefix and sequential number gave individual gray literature documents and enduring bibliographic identity comparable to that of formal journal publications. With the development of Eugene Garfield’s Science Citation Index (SCI), interest also grew in using citations as a proxy for relevance (Csiszar, 2023). Standardized report numbers brought preprints for physicists within this vicinity, but they still had to rely on librarians to perform the searches:

> “As more physicists discovered SCI’s purpose and utility, we found ourselves struggling through more and more manual searches in its profoundly unsatisfactory pages […] We welcome the potential capacity of SPIRES to allow us to easily bring these citation searches up-to-date in our own preprint collection (a year or more ahead of the printed index).” (Addis, 1970, p. 16)

Furthermore, enforcing report-number discipline enabled transnational interoperability across physics libraries, which could reconcile their local preprint collections against SLAC’s “virtual” catalog. This was especially helpful for libraries wishing to “weed out” their collections employing PPF’s “Anti-Preprints” list. Conventionally, “the preprint librarian personally compares the Tables of Contents of each new physics journal with our preprint holdings to locate published preprints.” (Addis, 2017, p. 23) The publication of standardized report numbers, as well as the PPF issue in which a preprint was originally listed, allowed librarians to discard redundant papers and update bibliographic information in their catalogs to a formal journal article reference, without having to scan each new issue of *Physical Review* or *Nuovo Cimento*. A few years after the first weekly runs of PPF, the SLAC library additionally began producing cumulative lists of “Anti-Preprints” from the SPIRES database. These cumulations covered several years of tracking preprints’ transitions to journals and proceedings and could be ordered separately at a higher rate (between $15 and $25), allowing preprint librarians worldwide to do an inventory of their preprints collections.

Crucially, bibliographic standardization also helped librarians draw the conceptual boundaries of the field as such – for instance, excluding papers on “low-energy physics” or “plasma physics” from inclusion in accession lists (Roth, 2026b). Through these backgrounded acts of inclusion, exclusion, and alphanumeric coding, librarians on a weekly basis constructed the operational perimeter of “high-energy physics.” However, the rigid identifiers that let librarians control the surge of preprints took on a very different social life in the hands of physicists.

## The world of physicists: monitoring the field through metadata

In the social world of particle physics, the standardized bibliographic reporting of SLAC’s PPF newsletter was turned from a tool of library governance into a competitive tool to monitor the research community. Physics had been a fast-moving field since the early twentieth century and its communication practices were accordingly premised on speed (Baldwin, 2014). They strove to get claims into print fast to establish priority in the eyes of their peers for an idea or finding. Simultaneously, keeping up to date with current trends was essential to not fall behind. Waiting for journal articles to appear, which could take months or even years, therefore often meant risking intellectual obsolescence and becoming out of touch with the currents of the field (Kaiser, 2005). Publishers tried to adapt to the quick pace through an innovation called “letter journals,” which allowed announcing results in short articles to be followed up later by full papers (Baldwin, 2014). These venues, however, often proved unreliable since physicist used them to make big claims that were seldom backed up by detailed results (Goldschmidt-Clermont 2002 [1965]). Additionally, since the 1940s, physicist increasingly demanded “preprints in order to keep up with the fast-moving research currents.” (Kaiser, 2005) The hope was to know what was happening in the field before it entered the scientific record as an established fact.

However, tracking the literature was not only a means to stay up to date. The bulletin’s metadata architecture was also a convenient way to keep tabs on the competition and surveil the fate of one’s own – or one’s group’s – outputs. Although much of the field is premised on group work and collaboration, competition is at the heart of high-energy physics, which is seen as a driver towards progress and personal success (Gaston, 1973; Traweek, 1988). As Traweek (1988, p. 91) observes in here ethnography: “The physicists see themselves as an elite whose membership is determined solely be scientific merit. […] Competitive individualism is considered both just and effective.” According to Gaston in his thorough sociological investigation of high-energy physics in Britain, competition is an overarching theme that defines behavior of both theorists and experimentalists. As one of his respondents tellingly reveals:

> “It has been known that people [i.e., physicists] will take or borrow or acquire other people’s ideas. Alternatively, other people are afraid that their ideas will be stolen or borrowed. There is naturally in any group of people a desire to be first with an idea.” (Gaston, 1973, p. 108)

Against this backdrop, PPF provided an ideal instrument to observe the worldwide community in granular detail before the invention of the World Wide Web and help physicists know who they were up against. The visual layout of the preprints list, tabular rows that organize the computer-generated library information, listed incoming manuscripts alphabetically by report number, pairing them with manuscript titles, authors, and their affiliations, as shown in figure 2. By clustering entries under institutional prefixes, the layout provided readers with a visual cue that allowed them to scan the list rapidly for output from rival laboratories anywhere in the world.

26 DECEMBER 1969

PPF-69 - 48

**Preprints in Particles and Fields**

| Report No. | * | Title | Authors |
|---|---|---|---|
| BNL-14222 | E | EXPERIMENTAL TESTS OF (rho, A2) AND (K*, K**) EXCHANGE DEGENERACY IN FORWARD MESON - BARYON SCATTERING. n.d. 39p. | Kwan Wu Lai, James Louie (Brookhaven) |
| CERN-TH-1105 | T | FINAL STATE COULOMB CORRECTIONS TO NEUTRINO REACTIONS. Dec 1969. 21p. | O. Nachtmann (CERN) |
| CERN-TH-1109 | T | POLARIZATION EFFECTS IN p p AND anti-p p SCATTERING AT HIGH ENERGIES. Nov 1969. 12p. | M. Jacob, J. Weyers (CERN) |
| Print-69-3147 (CLAREMONT) | T | GENERAL FERMION REGGEIZATION WITHOUT PARITY DOUBLING. Dec 1969. 4p. | S.A. Klein (Claremont Coll.) |
| COO-881-264 | T | ANALYSIS OF CROSSING SYMMETRY VIOLATION IN A UNITARIZED pi pi SCATTERING AMPLITUDE. Nov 1969. 19p. | H.M. Lipinski (Wisconsin U., Madison) |
| COO-1428-152 | E | CONFIRMATION OF A NEW LAMBDA pi RESONANCE IN THE REACTION K-minus + n ---> LAMBDA + pi-plus + pi-minus + pi-minus. Nov 1969. 13p. | A.C. Ammann, A.F. Garfinkel, D.D. Carmony, L.J. Gutay, D.H. Miller (Purdue U.); W.L. Yen (Indiana U.-Purdue U., Indianapolis) |
| DEMO 69/3 | T | MODELS FOR HIGH-ENERGY PHOTOPRODUCTION PROCESSES. Nov 1969. 35p. | A. Verganelakis (Democritus Nuclear Research Center) |
| Print-69-3161 (DURHAM) | T | DUALITY FUNCTIONS IN A MESON BARYON MODEL. n.d. 13p. | D.B. Fairlie, K. Jones (Durham U.) |
| EFI-69-87 | T | MASS DEPENDENCE OF THE DIFFRACTION PEAK IN RESONANCE PRODUCTION AND THE MULTIPOINT VENEZIANO MODEL. Oct 1969. 12p. | Ronald E. Waltz (EFI, Chicago U.) |
| EFI-69-90 | T | FORM FACTOR MODELS AND CHIRAL SYMMETRY. Oct 1969. 11p. | P.H. Frampton (EFI, Chicago U.) |
| Print-69-3169 (ETH, ZURICH) | T | DESCRIPTION OF INSTABLE PARTICLES BY NONUNITARY IRREDUCIBLE REPRESENTATIONS OF THE POINCARE GROUP. Nov 1969. 23p. | Markus Simonius (ETH, Zurich) |
| Print-69-3157 (HARVARD) | E | ELASTIC ELECTRON - PROTON SCATTERING CROSS SECTIONS MEASURED BY A COINCIDENCE TECHNIQUE. n.d. 104p. | M. Goitein, R.J. Budnitz, I.L. Carroll, J.R. Chen, J.R. Dunning, Jr., K. Hanson, D.C. Imrie, C. Mistretta, Richard Wilson (Harvard U.) |
| Print-69-3163 (HARVARD) | E | TEST OF TIME REVERSAL INVARIANCE IN INELASTIC e-p SCATTERING. n.d. 93p. | J.A. Appel (Harvard U.); J.R. Chen (Penn U.); J. Sanderson, G. Gladding (Harvard U.); M. Goitein (UCRL, Berkeley); K. Hanson (Harvard U.); D.C. Imrie (University Coll. London); T. Kirk, R. Madaras, R.V. Pound, L. Price, Richard Wilson (Harvard U.); C. Zajde (Orsay, LAL) |
| Print-69-3148 (IAS, PRINCETON) | T | CROSSING SYMMETRY, OSCILLONS, POSITRONIUM, AND NARROW RESONANCES. n.d. 7p. | Joel Yellin (IAS, Princeton) |
| Print-69-3162 (IAS, PRINCETON) | T | THE EXISTENCE OF COVARIANT TIME ORDERED PRODUCT OF CURRENTS. n.d. 35p. | R.F. Dashen (IAS, Princeton); S.Y. Lee (UCLA) |
| ITP-264 | T | FACTORIZATION AND CYCLIC STRUCTURE IN THE GENERALIZED VENEZIANO MODEL. Sep 1969. 13p. | I. Montvay (Eotvos Lorand U.) |
| JINR-P4-4761 | T | GENERALIZED KRAMERS-FOKKER-PLANCK EQUATION. Oct 1969. 15p. (In Russian) | A.G. Bashkirov, D.N. Zubarev (Dubna, JINR) |
| JINR-P10-4769 | C | PROGRAM FOR CALCULATING KINEMATIC PARAMETERS OF THE ELECTRON TRACKS IN BUBBLE CHAMBERS AND THE RESULTS OF STATISTICAL TEST OF THIS PROGRAM. Nov 1969. 21p. (In Russian) | L.N. Gerdyukov, B.A. Manyukov, P.V. Shlyapnikov (Dubna, JINR) |
| KYUSHU-69-E-5 | T | FINITE ENERGY SUM RULES AND DUALITY OF SAKATON REARRANGEMENT DIAGRAMS. Oct 1969. 29p. | Masahiro Imachi (Kyushu U.) |
| Print-69-3156 (MASS. U., AMHERST) | T | ANALYTIC HARD PION METHODS: THE A1 rho pi SYSTEM. n.d. 46p. | J.J. Brehm, E. Golowich (Massachusetts U., Amherst) |
| Print-69-3158 (MPI, MUNICH) | T | CALCULATION OF THE TRANSITION MATRIX OF THE WICK-CUTKOSKY MODEL. Jun 1969. 14p. | E. zur Linden (Max Planck Inst., Munich) |
| Print-69-3159 (MPI, MUNICH) | T | O(5) CLASSIFICATION OF BETHE-SALPETER SOLUTIONS. Oct 1969. 15p. | P. Breitenlohner, E. zur Linden (Max Planck Inst., Munich) |
| Print-69-3160 (MPI, MUNICH) | T | INTEGRAL TRANSFORMATIONS IN MOMENTUM SPACE AND CONFORMAL INVARIANCE. Oct 1969. 7p. | L. Castell (Max Planck Inst., Munich) |
| Print-69-3145 (NORDITA) | T | CALCULATING PARTIAL WAVE AMPLITUDES ON THE LEFT-HAND CUT. Aug 1969. 24p. | J. Lyng Petersen (NORDITA) |

* C=Computing E=Experimental I=Instrumentation R=Review T=Theoretical

-2-

*FIGURE 2: Sample list of preprints in Issue PPF-69-48 (26 December 1969) of “Preprints in Particles and Fields,” reproduced from Appendix A of Rosenfeld et al. (1970). Entries are generated from the SPIRES database and are organized alphabetically by institutional report number rather than by particle physics subfield. Manuscripts from major centers and smaller departments are placed into a visually uniform typographic grid.*

The metadata format of the newsletter thereby helped reconfigure the socio-spatial geography of the discipline. As indicated above, prior to 1969, access to circulating preprints was governed by personal patronage and institutional prestige (Goldschmidt-Clermont, 2002 [1965]; Libbey & Zaltman, 1967). PPF disrupted these “invisible colleges” (Crane, 1972) by allowing subscribers to monitor the exact same weekly output from all major accelerator laboratories. Additionally, every informationally compressed paper occupied the identical typographic space on the list regardless of institutional prestige or factual length through the uniform rows of alphanumeric metadata. The list thereby created visibility through inclusion, which acted as a badge of membership and made one’s work recognizable to the global community. This was a marked departure from the hierarchical networks that determined information flows under the informal conditions of previous years. Making it on the list was therefore an opportunity to expose one’s work to the global physics community in efforts to boost one’s reputation. Delfanti (2016, p. 642) observes similar practices in the case of arXiv: “The archive is a detector that HEP physicists need to hit with their beams of papers, at the right time and with the right objects, in order to signal their existence and claim credit for what they have done.”

Crucially, the newsletter was also a tool to track if peers were rightfully acknowledging your work. Traweek (1988, p. 122) observes that “written materials, articles and preprints, are the commodities the physicists produce;” authors of “written accounts own the information in the account. Any subsequent users of that new information must pay royalties to the authors in the form of homage or credit, thereby increasing the accumulating reputation of the authors.” Physicists are keen on knowing who and which groups are working on what and where (Gaston, 1973, pp. 119ff.). However, “Distribution of preprints provides a channel of communication without referees. Any control over nonreference is missing and there is no immediate sanction such as requirements by editors to cite others.” (Gaston, 1973, p. 114) For this concern, PPF constituted a logistical medium to “organize and orient, to arrange people and property” (Peters, 2015, p. 37), physics users and commodities. Physicists read the weekly newsletter not as a static archival index, but as a live tactical map of the discipline’s moving frontier. Scanning the weekly list allowed researchers to identify rival groups converging on similar work, pivot their own ongoing work, and contact authors to request full-text copies before a debate entered the formal journal literature. In extreme cases, it provided an opportunity for “anticipation,” or “being beaten” to staking a claim to priority (Gaston, 1973, p. 91).

To achieve such utility, the newsletter acted like a virtual interface into the network of metadata references contained in the SPIRES preprints database. It appropriated the operational abilities of the catalog and the list to generate a comprehensive automated disciplinary grid – with a refresh rate of exactly one week. In theories of cultural techniques, the “ontological effect of the grid is the modern concept of place and being-in-one’s place based on the media-theoretical distinction between data and address.” (Siegert, 2015, p. 97) Grids have played a profound role in both the representation of knowledge and spatial governance (Foucault, 2009). The newsletter’s metadata combined both functions into an observational tool. The preprints metadata that PPF contained (especially, author names, affiliations, and subject categories) comprised address information similar to the library catalog, just on a global scale.

Traditional library catalogs describe the virtual place of a bibliographic item within the symbolic order of a list and connect these to real locations on library shelves (Clark, 2006, pp. 297–335; Krajewski, 2011). However, instead of pointing to locations on a physical library, the newsletter pointed to desired items anywhere in the world. Per postcard or letter, users could retrieve them through a network of authors, institutions, and readers via the logistics of airmail distribution. The same operational references, enabled by the granularity of the metadata, however, also allowed physicists to identify those places and groups, which were of interest to their own work – whether as a threat to one’s own priority or as a victim to be anticipated. In this way, the mainframe-automated bibliographic newsletter spun a virtual grid that determined the location of research topics and researchers worldwide, manifesting citadels and peripheries in the field.

The SPIRES database also enabled citation search capabilities from the IBM terminals on the Stanford campus. For physicists, citation searches were of value because, next to general subject searches, they allowed tracing “the fate of a specific piece of work” and checking “whether a particular author is doing work that others find useful. (‘Publish or perish’ is giving way to ‘be cited or be sunk’.)” (Addis, 1970, p. 16) These features thus went well with physicists’ psychology of wanting to know what was going on regarding their own research areas.

## The world of journals: anti-preprinting and editorial diplomacy

While PPF allowed librarians to control informal documents and physicist to police the competition, it also helped appease the world of physics publishing, particularly because of its “Anti-Preprints” section. Although preprints were a nuisance to physics journals, editors secretly celebrated SLAC’s information bulletin. In wake of the PIE experiment in the 1960s, editors of leading physics journals like *Physical Review* and *Physical Review Letters* warned that the organization of preprint distribution would create a parallel world of physics communication that lacked the checks and balances of the formal publishing system. In a 1965 editorial for *Physical Review Letters*, which itself had come under pressure for the reasons described above, Samuel Goudsmit, chief editor, noted:

> “Recently a few theorists have proposed a plan [for a] central register of preprints and other unpublished reports and a rapid distribution of lists of preprint titles and authors. We believe that this is highly undesirable, as it would raise the unrefereed and unedited preprint to virtually the same status as a formal publication.” (Goudsmit, 1965, p. 543)

His concern was with the scientific record and with the journal’s function to register claims to priority, noting somewhat sarcastically that “The next step might be to equip theorists with portable recorders so that all their statements about physics, including those uttered in their sleep, would be preserved on tape.” (ibid.) If preprints achieved the same status as journal articles, assigning priority would become a murky business, Goudsmit and others feared.

26 DECEMBER 1969

PPF-69 - 48

**Anti - Preprints**

| First Author | PPF Nº | Partial Title, Date, Report Nº | Publication Info. |
| --- | --- | --- | --- |
| | | "ANTI-PREPRINTS" is a bi-weekly list of erstwhile preprints which have been published in current journals. The preprints may now be discarded, and reference made to the journal publication. The list is alphabetical by first author. Titles with no PPF number in column 2 are those which predate PPF. | |
| Alexander, Gideon | 69-28 | LAMBDA AND SIGMA INTERACTIONS WITH PROTONS. Jul 1969. 15p. <TAUP-96-69> | Proc.Intnl.Conf.Hypernuclear* Physics:5-50,1969 |
| Cheng, Hung & Tai Tsun Wu | 69-41 | LONGITUDINAL MOMENTUM DISTRIBUTION OF PIONIZATION PRODUCTS. n.d. 8p. <PRINT-69-2774(MIT)> | Phys.Rev.Lett.23:1311,1969 |
| Cline,D., et al. | 69-22 | STUDY OF Y-N AND Y-Y INTERACTIONS USING FINAL STATE INTERACTIONS. n.d. 65p. <PRINT-69-1538(Hawaii,etc.)> | Proc.Intnl.Conf.Hypernuclear* Physics:92-158,1969 |
| Cline,D., et al. | 69-28 | TEST OF (rho, A-2) EXCHANGE DEGENERACY, DUALITY, AND EVIDENCE FOR SECONDARY TRAJECTORIES OBTAINED FROM (KN, anti-K-N) CHARGE EXCHANGE REACTIONS. n.d. 12p. <PRINT-69-1927(Hawaii)> | Phys.Rev.Lett.23:1318,1969 |
| Dalitz,R.H. | 69-40 | THE PRESENT PROBLEMS AND FUTURE OUTLOOK IN LAMBDA-HYPERNUCLEAR PHYSICS. n.d. 48p. <PRINT-69-2679(Oxford)> | Proc.Intnl.Conf.Hypernuclear* Physics:708,1969 |
| Dubovikov,M.S. & I.M.Narodetskii | | INTERFERING EVENTS IN THE DECAY X ---> pi + rho AND THE DETERMINATION OF THE QUANTUM NUMBERS OF THE A-2 MESON. Apr 1968. 19p. <ITEP-608> (IN RUSSIAN) *Title changed in journal* | Sov.J.Nucl.Phys.8:716,1969 (IN ENGLISH) |
| Eisenberg,Y., et al. | 69-43 | PHOTOPRODUCTION OF THE A-2 MESON IN THE REACTION gamma + p ---> n + pi-plus + pi-plus + pi-minus AND AN ESTIMATE OF THE A-2 gamma pi WIDTH. Nov 1969. 8p. <SLAC-PUB-690> | Phys.Rev.Lett.23:1322,1969 |
| Englert,F., et al. | 69-33 | THE OPTICAL LIMIT OF RELATIVISTIC SCATTERING. n.d. 24p. <PRINT-69-2313(Brussels)> | Nuovo Cim.64A:561,1969 |
| Heckman, Harry H. | 69-27 | WHAT'S NEW AND OLD IN THE RANGE-ENERGY RELATION? May 1969. 22p. <UCRL-19214> | Proc.Intnl.Conf.Hypernuclear* Physics:199,1969 |
| Hite, Gerald E. | 69-07 | REVIEW OF RECENT DEVELOPMENTS OF THE REGGE POLE MODEL. n.d. 184p. <PRINT-69-498(Oregon)> | Rev.Mod.Phys.41:669,1969 |
| Honecker,R., et al. (Aachen-Berlin-Bonn-CERN-Cracow... Collab) | 69-32 | GENERAL CHARACTERISTICS OF PARTICLE PRODUCTION IN 16GeV/c pi-minus p INTERACTIONS. Jul 1969. 27p. <CERN/DPhII/Phys-69-18> | Nucl.Phys.B13:571,1969 |
| Jaffe, Arthur M. | 69-03 | WHITHER QUANTUM FIELD THEORY? Feb 1969. 19p. <PRINT-69-270(Harvard)> | Rev.Mod.Phys.41:576,1969 |
| Krammer,M. & U.Maor | 69-15 | A rho + R REGGE POLE MODEL FOR ISOBAR PRODUCTION. n.d. 22p. <TAUP-78-69> | Nucl.Phys.B13:651,1969 |
| Kunselman,Raymond & Clyde E.Wiegand | 69-36 | KAON MASS MEASUREMENT FROM KAONIC ATOM RAYS. Jul 1969. 8p. <UCRL-19251> | Proc.Intnl.Conf.Hypernucl.* Physics:889,1969 |
| Lyth,D.H. | 69-28 | A NEW CLASS OF DISPERSION SUM RULES. Jun 1969. 10p. <PRINT-69-1116(Rev.)(Lancaster)> | Nuovo Cim.Lett.2:724,1969 |
| Malkin,I.A. & V.I.Manko | | THE DYNAMICAL SYMMETRY OF THE RELATIVISTIC CHARGED PARTICLE IN A CONSTANT MAGNETIC FIELD. n.d. 19p. <Lebedev 68-80> | Sov.J.Nucl.Phys.8:731,1969 |
| Michael, C. | 69-32 | EXCHANGE DEGENERACY, DUALITY AND REGGE CUTS. Jul 1969. 14p. <PRINT-69-2207(ANL)> | Nucl.Phys.B13:644,1969 |
| Mitra,A.N. | 69-25 | QUARK MODEL, PARTIAL SYMMETRY AND VBBI COUPLINGS. Jun 1969. 19p. <IC/69/49> | Nuovo Cim.64A:603,1969 |
| Moffat,J.W. | 69-21 | CROSSING SYMMETRIC REGGE POLE MODEL FOR pi-pi SCATTERING. Jun 1969. 12p. <IC/69/42> | Nuovo Cim.64A:485,1969 |
| Petersson,B. & N.A.Tornqvist | 69-24 | APPLICATION OF THE GENERALIZED VENEZIANO MODEL TO K-minus + p ---> pi-plus + LAMBDA. Jun 1969. 29p. <CERN-TH-1040> | Nucl.Phys.B13:629,1969 |
| Ram,B. | | PHENOMENOLOGICAL A-N POTENTIALS AND A BINDING IN NUCLEAR MATTER. May 1969. 13p. | Proc.Intnl.Conf.Hypernuclear* Physics:912,1969 |
| Reiff,H. & M.Veltman | 69-32 | MASSIVE YANG-MILLS FIELDS. Jun 1969. 32p. <LPTHE-TH-69/43> | Nucl.Phys.B13:545,1969 |
| Roberts,R.G. | 69-21 | CORRELATION EFFECTS BETWEEN PIONS IN THE REACTIONS anti-p + p ---> n + pi. Jun 1969. 20p. <CERN-TH-1039> | Nucl.Phys.B13:662,1969 |
| Slovinskii,B., et al. | | INVESTIGATION OF ELECTRON-PHOTON SHOWERS INDUCED BY gamma QUANTA AT 100, 200, 500, AND 2000 MeV IN LIQUID XENON. 1968. 19p. <JINR-P1-3919> (IN RUSSIAN) | Sov.J.Nucl.Phys.9:73,1969 (IN ENGLISH) |

-3-

*FIGURE 3: “Sample of an “Anti-Preprints” list contained in Issue PPF-69-48 (26 December 1969) of “Preprints in Particles and Fields,” reproduced from Appendix A of Rosenfeld et al. (1970). The list pairs former preprints, using title, date, and institutional report number (center), with journal publication information (right). It also gives the issue in PPF in which the preprint was first listed.*

Simon Pasternack, editor of *Physical Review*, took the same line. In a 1966 debate on preprints and the PIE project published in *Physics Today*, he provided a scathing commentary on a loss of quality that threatened physics communication with the proliferation of preprints:

> “Impersonal preprint and document distribution (whether through PIE or some of the present abuses of the preprint system) amounts to sending ‘do-it-yourself kits’ – asking every recipient to waste his time fretting over details that refereeing and editing would have cleared up, reading discursive and nonoriginal material only to decide it was not worth reading, swallowing and propagating misleading claims, and so forth.” (Pasternack, 1966, p. 66)

Journal editors thus loathed the idea of a formalized and centralized preprint distribution as the PIE project proposed (Crane, 1972, p. 122f.). It thus required a way to keep the world of formal and orderly publishing and that of informal communication clearly separated. The PPF newsletter, as an informational resource, however, offered a way to pacify editorial anxieties and safeguard journals’ monopoly on formal publishing.

The “Anti-Preprints” section of the newsletter systematically tracked and announced when a previously listed preprint had been formally published in a peer-reviewed journal, comparing the original institutional report number with the permanent journal title, volume, page number, and publication date, as shown in figure 3. The list employed a similar visual grid as the listing of incoming preprints. However, by juxtaposing the bibliographic data of the preprint manuscript and its journal article counterpart, guiding the movement of readers eyes from left to right, it staged the ontological transition of the informal gray literature to a certified addition to the scientific record.

As an integral part of the newsletter and principal part of handling preprints at SLAC (and other libraries), this section encoded a temporal division of labor into its weekly metadata architecture. The preprint list, on the one side, governed the fast and provisional present of active research; while “Anti-Preprints,” on the other, monitored the transition of titles into the slow and permanent archive of science. In this regard, PPF performed important jurisdictional boundary work (Gieryn, 1983; 1999). It assigned matters of quality of text and argument and of official records of priority clearly to the purview of journals – although library’s regular preprints lists were increasingly used as a way to claim priority (cf. Roth, 2026b). Nevertheless, PPF served as an institutional guarantee to publishers that preprints remained “temporary documents whose function is to bridge the time-gap created by publication delays” (Goldschmidt-Clermont 2002 [1965]) and did not constitute permanent substitutes for peer-reviewed articles. It is therefore not without a bit of irony that one of the most vocal critics of preprints in the 1960s was reported as celebrating SLAC’s bulletin to Arthur Rosenfeld, one of the initiators of PPF:

> “Also, I Know that Si[mon] Pasternack, the Editor of the Physical Review is enthusiastic about the PPF way of dealing with the preprint problem and himself uses “Anti-preprints” extensively in editing the references in papers for the Phys. Rev.” (Rosenfeld et al., 1970, p. 28)

This function can also be attributed to the metadata architecture that defined the newsletter and its socio-material assemblage. It acted as a boundary mechanism (Star & Griesemer, 1989) that could be read from different angles and aligned with diverging interests. Through the abstraction of information form the physical and textual media of papers, it had the capacity to differentiate and redirect epistemic interests. For journal editors, the newsletter and its “Anti-Preprints” list redirected readers away from the informal report number and toward the canonical journal citation and therefore away from the messiness of informal communication and to the “orderliness of communication.” (Pasternack, 1966, p. 66) Far from posing a threat to the physics journals, therefore, SLAC’s newsletter helped sustain the hybrid publication ecology that characterized physics and in which rapid informal circulation and formal peer review coexisted.

## Conclusion

Physics Libraries were pivotal in establishing the pre-Web preprint infrastructure (Roth, 2026a). Not only did they create the methods needed to handle preprints as bibliographic items; through various intersecting cultural techniques that characterized their practices, these libraries furthermore helped shape physics communication in conceptual, temporal, and spatial dimensions. The SLAC library’s weekly newsletter “Preprints in Particles and Fields” (Rosenfeld et al., 1979), as this paper shows, was a major element in the evolving infrastructure for preprints in physics. Through standard codes and practices for registering and tracking papers, as well as through its weekly rhythm, it had the ability to connect the various local library preprint catalogs into a global information infrastructure. This allowed mapping activities that were of interest to the different worlds of physicists, librarians, and journal editors.

The main technical achievement of PPF was the extraction of metadata from the incoming physical papers, making it operational and legible in different domains, thus helping generate a new vision of the physics field. Physicists, who decoded the weekly stream of metadata and used it as a proxy for charting research activities on the global map of particle accelerator centers, could thereby monitor what their competition was up to. Librarians, keen on keeping their collections updated and in order, saw in it a standard reference against which they could align local preprint archives, thus creating a global virtual catalog of ephemeral scientific writings. For editors, who praised the tracking of “Anti-Preprints,” the newsletter officially registered the transition of a formerly gray piece of preprint literature into the permanent record of the scientific journal, thereby keeping the domains of informal preprints communication and formal journal publishing separate.

Today, the preprint infrastructure is seen as integral to the strategies and policies of open access and open science, since it allows circumventing the economies of formal publishing, boost the autonomy of scientific authors, and make knowledge widely and freely accessible (Leonelli, 2023, 15). In many respects, the SLAC case seems to support this general conviction: PPF broke the monopoly of “invisible colleges” (Crane, 1972) in physics: researchers had to no longer rely mainly on the hierarchical social networks for current information about what was going on in their field. They equally no longer needed to wait for slow and cumbersome journals to churn out issues containing the (then outdated) latest ideas in particle and nuclear physics and could instead rely on a regular airmailed update that tracked all new papers in circulation.

However, the case of SLAC’s preprints bulletin offers two further messages, which help better contextualize current debates of open access and open science – one that relates to scientific discipline and the other to the general communication culture in science.

In terms of discipline, the PPF example shows that the preprint infrastructure developed in mutual relationship between its user group and its architects. The SPIRES database, for example, explicitly sought to encode the user behavior of particle physicists into its retrieval system (Parker, 1971). But librarians were generally very observant of what physicists needed and desired (Goldschmidt-Clermont, 2002 [1965]; Rosenfeld et al., 1970) and did not flinch from reinventing their own practices in the process. Next to adopting media for announcements and news, this included a novel orientation to selectivity, which ensured the smooth functioning of information flows, controlled the boundaries of the physics discipline, and helped classify communications as relevant or irrelevant (Roth, 2026b). In other examples, studies have shown how technologies and institutions for opening communication in science can also incorporate mechanisms of closure (Kelty 2012). However, the mutual interdependence of library preprint technologies and physics communication behavior not only secured the success of the preprint information infrastructure, in contrast to PIE; it also means that a great deal of the physics communication culture’s DNA is encoded into the infrastructure as such, which needs to be considered in open access and open science strategies. Focusing mainly on technologies for creating public access to research outputs risks great frictions if strategies lack sensitivity to the disciplinary entanglements of the preprint infrastructure, or how fields have adopted it with regard to their disciplinary cultures.

In terms of communication culture more generally, the message I want to convey can be sated negatively: installing open access infrastructures alone will not enable open science; it requires a cultural change in scientific communication culture, which has to do with how the literature helps us see our fields. Particle physicists have been socialized into seeing their discipline through the literature disassembled into metadata for more than a half century, which is way of seeing the world of science that is complementary to the preprint infrastructure. As I tried to illustrate, this comprises different understandings of what the literature is, compared to the understanding associated with conventional journal publishing (cf. Halfmann & Horbach, 2025). While most of the academic community’s communication culture remains premised on the tradition of the academic journal, physicists are way ahead of other fields in terms of a cultural change that allows them to see their field beyond the confines of academic publishing. That most of science remains stuck to journals has, of course, also to do with the tight grip that multinational publishing conglomerates retain on scientific publishing. But if we want to transition to an infrastructure of openness like that of the physicists, it requires learning to see our disciplines through measures, data, and information that transcend the journal infrastructure and valuation tools, such as the journal impact factor.